\documentclass[amssymb,nobibnotes,nofootinbib,aps,preprintnumbers,prd]{revtex4}

 \usepackage{here}

\usepackage[dvipdfmx]{graphicx}
\usepackage{amssymb,amsfonts,amsmath,bm,color,multirow,cases,empheq,hyperref}
\usepackage{mathrsfs}
\definecolor{darkergreen}{rgb}{0,0.5,0}

\usepackage{enumerate}
\usepackage{ulem}
\usepackage{afterpage}
\hypersetup{%
 setpagesize=false,
 bookmarksnumbered=true,%
 bookmarksopen=true,%
 colorlinks=true,%
 linkcolor=blue,%
 citecolor=red}
\newcommand{\fr}[1]{\frac{1}{#1}}

\newcommand{\cD}{{\mathcal D}}

\newcommand{\nonum}{\nonumber\\ }

\newcommand{\cout}[1]{}

\newcommand{\arrayL}[1]{\left(\begin{array}{#1}}
\newcommand{\arrayR}{\end{array}\right)}
\newcommand{\arrayLb}[1]{\left[\begin{array}{#1}}
\newcommand{\arrayRb}{\end{array}\right]}

\begin{document}
\title{
Dynamical stability of capped black holes against bubble deformations
}

\author{ Ryotaku Suzuki}
\email{suzuki.ryotaku@nihon-u.ac.jp}
\affiliation{Laboratory of Physics, College of Science and Technology, Nihon University,\\
Narashinodai 7-24-1, Funabashi, Chiba 274-8501, Japan}

\author{Shinya Tomizawa}
\email{tomizawa@toyota-ti.ac.jp}
\affiliation{\vspace{3mm}Mathematical Physics Laboratory, Toyota Technological Institute\vspace{2mm}\\Hisakata 2-12-1, Tempaku-ku, Nagoya, Japan 468-8511\vspace{3mm}}

\begin{abstract}

We investigate the dynamical stability of capped black holes recently constructed in five-dimensional minimal supergravity. These are non-BPS, non-extremal black holes with spherical horizon topology $S^3$, but with a nontrivial domain of outer communication (DOC) topology $[\mathbb{R}^4\#\mathbb{CP}^2]\setminus\mathbb{B}^4$. Despite their spherical horizons, they exhibit nonuniqueness with the Cveti\v{c}--Youm black holes for the same conserved charges.
Instead of performing a full linear perturbation analysis, we employ the effective approach developed by Elvang, Emparan, and Virmani for studying the stability of black rings. We find that the mechanical stability against bubble-size deformations is largely consistent with the thermodynamic preference, although a discrepancy appears near the stability threshold. In particular, our results suggest that capped black holes with sufficiently large bubbles are mechanically stable, whereas those with smaller bubbles tend to be unstable. This instability may involve the  bubble being absorbed by the horizon or moving away from it, potentially leading to a change in the exterior topology.

\end{abstract}

\date{\today}
\preprint{TTI-MATHPHYS-48}

\maketitle

\section{Introduction}

Black holes in higher-dimensional gravity exhibit a much richer variety of geometries and topologies than their four-dimensional counterparts. While uniqueness theorems and topological restrictions strongly constrain four-dimensional asymptotically flat black holes, higher dimensions allow multiple rotational planes and nonspherical horizons. The Tangherlini solution extends the Schwarzschild black hole to arbitrary dimensions~\cite{Tangherlini:1963bw}, while the Myers--Perry family describes rotating vacuum black holes with independent angular momenta~\cite{Myers:1986un}. Beyond these spherical black holes, Emparan and Reall constructed the first five-dimensional black ring with horizon topology $S^1\times S^2$~\cite{Emparan:2001wn}. Its existence demonstrated the failure of black-hole uniqueness in higher dimensions, since black rings and Myers--Perry black holes can share the same mass and angular momenta. The construction of a doubly rotating vacuum black ring~\cite{Pomeransky:2006bd} further enriched the solution space (see Refs.~\cite{Emparan:2008eg,Reall:2012it} for reviews). The diversity of higher-dimensional black holes extends beyond horizon topology to the topology of the domain of outer communication (DOC). The topological censorship theorem imposes restrictions on the exterior topology under appropriate causal, asymptotic, and energy conditions~\cite{Friedman:1993ty}, but does not exclude nontrivial higher-dimensional homology. In particular, Hollands, Holland, and Ishibashi showed that spatial sections of the DOC in five-dimensional stationary black holes can involve connected sums with $\mathbb{CP}^2$ and $S^2\times S^2$ factors~\cite{Hollands:2010qy}. Thus, even a black hole with a spherical horizon may possess a nontrivial exterior topology, distinct from $\mathbb{R}^4\setminus\mathbb{B}^4$. Whether such configurations can be realized as regular spacetimes is a separate question. Static asymptotically flat black holes are strongly constrained by higher-dimensional uniqueness theorems~\cite{Gibbons:2002bh,Gibbons:2002av}. For stationary charged rotating black holes in five-dimensional minimal supergravity, a uniqueness theorem has also been established under the assumptions of two axial symmetries, a spherical horizon, and a trivial DOC topology~\cite{Tomizawa:2009ua}. The last assumption is essential, since its removal allows the possibility of distinct spherical black holes with identical conserved charges but different exterior topologies.

\medskip
In five-dimensional minimal supergravity, nontrivial exterior topology can be supported by magnetic fluxes threading compact two-cycles, which carry local information not necessarily determined by conserved charges at infinity. Kunduri and Lucietti constructed a supersymmetric spherical black hole with a nontrivial exterior topology involving an $S^2\times S^2$ connected-sum factor~\cite{Kunduri:2014iga}, demonstrating that regular, asymptotically flat black holes can possess nontrivial exterior cycles. These configurations also require a generalized formulation of black-hole thermodynamics, in which local magnetic fluxes and potentials contribute to the first law and Smarr relation~\cite{Kunduri:2013vka}. Beyond the existence and thermodynamics of such solutions, their dynamical stability remains an important question. Stationary black holes need not be stable against time-dependent perturbations, as illustrated by the Gregory--Laflamme instability of black strings~\cite{Gregory:1993vy} and the ultraspinning instability of rapidly rotating Myers--Perry black holes~\cite{Emparan:2003sy}. For black holes with nontrivial exterior topology, the size of a compact bubble introduces an additional geometric degree of freedom whose stability is not determined solely by the horizon properties. A complete perturbative stability analysis is generally difficult, particularly in supergravity, where gravitational and electromagnetic perturbations are coupled. Effective mechanical and thermodynamic approaches therefore provide useful alternatives, although they do not establish stability against arbitrary perturbations. For example, turning points in an equilibrium phase diagram may indicate marginal modes but do not identify all possible instabilities~\cite{Arcioni:2004ww}. Similarly, greater entropy at fixed conserved charges does not necessarily imply dynamical stability. These distinctions are particularly relevant for capped black holes, which possess multiple branches distinguished by the size of an exterior bubble.

\medskip
A concrete setting in which to investigate these issues is provided by the capped black holes constructed
in our previous works~\cite{Suzuki:2023nqf,Suzuki:2024phv,Suzuki:2024abu}. They are asymptotically flat, stationary, biaxisymmetric solutions of the bosonic sector of five-dimensional minimal ungauged supergravity. A capped black hole has a connected horizon with spherical topology $S^3$. The distinctive feature is a finite, disk-shaped bubble adjoining the horizon: it arises from a compact rotational axis ending at a regular point outside the black hole. On a spatial hypersurface the DOC has the nontrivial topology
\begin{equation*}
\mathrm{DOC}\cap\Sigma\simeq
\bigl[\mathbb{R}^{4}\#\mathbb{CP}^{2}\bigr]\setminus\mathbb{B}^{4},
\end{equation*}
which differs from the topology $\mathbb{R}^{4}\setminus\mathbb{B}^{4}$ of the corresponding conventional spherical black hole. Although the horizon is spherical, the bubble and its associated two-cycle distinguish the global exterior geometry. The solutions are arranged so that the rotational axes and horizon are regular, with no conical or Dirac--Misner string singularities, and the physical parameter domain excludes curvature singularities and closed timelike curves on and outside the horizon~\cite{Suzuki:2024abu}.
The initial capped black-hole construction involved three independent parameters~\cite{Suzuki:2023nqf,Suzuki:2024phv}. A more general four-parameter non-BPS family was subsequently obtained by combining Ehlers and electric Harrison transformations and imposing the appropriate regularity and topology conditions~\cite{Suzuki:2024abu}. The independent conserved quantities can be chosen as the mass $M$, two angular momenta $J_\psi$ and $J_\phi$, and electric charge $Q$. The resulting phase structure is considerably richer than that of the conventional Cveti\v{c}--Youm black hole~\cite{Cvetic:1996xz,Cvetic:1996kv}. In an overlapping region of conserved-charge space, two distinct capped black holes exist with exactly the same $(M,J_\psi,J_\phi,Q)$. They are called the {\it large-bubble} and {\it small-bubble} branches, according to the relative area of the exterior disk-shaped bubble. Although their asymptotic charges coincide, the two solutions can be distinguished by local quantities associated with the bubble, such as its magnetic flux or magnetic potential.

\medskip
The branch structure has immediate thermodynamic implications. At fixed conserved charges, one may compare the horizon areas, or equivalently the Bekenstein--Hawking entropies, of the two capped black holes with that of the Cveti\v{c}--Youm black hole. The analysis of Ref.~\cite{Suzuki:2024abu} shows that the ordering depends on the position in parameter space. In part of the coexistence region the large-bubble branch has greater entropy than the conventional charged rotating black hole, whereas elsewhere the Cveti\v{c}--Youm black hole is favored. The small-bubble branch can occasionally have more entropy than the large-bubble branch near the critical curve, although in the reported comparisons it remains below the corresponding Cveti\v{c}--Youm entropy. Thus the designation ``large'' or ``small'' is geometric, rather than a universal classification by entropy. The presence of several branches meeting at a critical curve suggests a possible connection to marginal deformations, but an entropy diagram cannot by itself determine the mechanical response to a variation of bubble size.
Indeed, for these solutions the first law contains a contribution from the exterior cycle in addition to the familiar horizon terms. With conventions appropriate to the capped black-hole construction, its structure takes the form
\begin{equation*}
 dM=\frac{\kappa}{8\pi G_5}\,dA_H
 +\omega_\psi\,dJ_\psi+\omega_\phi\,dJ_\phi
 +\Phi_H\,dQ+\frac{1}{2}Q_{\mathcal D}\,d\Phi_{\mathcal D},
\end{equation*}
where $\Phi_{\mathcal D}$ and $Q_{\mathcal D}$ denote the appropriate local bubble potential and flux in the conventions of Refs.~\cite{Kunduri:2013vka,Suzuki:2024abu}. This extra term must be kept in mind when defining a deformation that fixes specified physical quantities. In particular, holding the asymptotic charges fixed does not automatically fix the local magnetic data. The dynamical stability of the large- and small-bubble branches therefore remains a separate question, even where their thermodynamic preference is known. It is this question that motivates the present work.

\medskip
A useful method for probing a particular mechanical (in)stability without solving the full perturbation equations was developed by Elvang, Emparan and Virmani in their study of neutral rotating black rings~\cite{Elvang:2006dd}. Their approach uses a continuous family of stationary configurations that deliberately violate the balance condition. A balanced black ring is free of conical singularities, whereas a generic member of the larger parameter family possesses a conical defect on the disk bounded by the ring. The defect can be interpreted as an external mechanical support that maintains an otherwise unbalanced ring at a prescribed radius. By examining the sign of the force needed to support a ring slightly displaced from its equilibrium radius, one can infer whether the ring tends to return to equilibrium or to move farther away from it. Although the deformed configurations are not regular sourceless black holes, they provide a controlled off-equilibrium probe of one specific deformation direction.
For the singly rotating neutral ring, the conical deficit $\delta$ determines a membrane tension 
\begin{align}\label{eq:deftension}
\tau=\frac{3\delta}{16\pi G_5}
\end{align}
in the normalization used in Ref.~\cite{Elvang:2006dd}. Taking an appropriate measure $R_1$ of the ring's inner $S^1$ radius, the authors introduced a schematic radial potential
\begin{equation}
 V(R_1)=-\int^{R_1}\tau(\widetilde R_1)\,d\widetilde R_1.
\end{equation}
The equilibrium condition is $\tau(R_1^{\mathrm{eq}})=0$. The curvature of this potential at an equilibrium configuration is
\begin{equation}
 V''(R_1^{\mathrm{eq}})
 =-\left.\frac{d\tau}{dR_1}\right|_{R_1=R_1^{\mathrm{eq}}},
\end{equation}
where the derivative is taken along a specified off-equilibrium family, for example at fixed angular momentum together with either fixed mass or fixed horizon area. A positive curvature $V''(R_1^{\rm eq})>0$ corresponds to a restoring response under this radial deformation, while a negative curvature $V''(R_1^{\rm eq})<0$ signals a runaway response. Since the probe is restricted to stationary, symmetry-preserving deformations, this criterion should not be confused with a complete spectral analysis of gravitational perturbations.
Applied to the phase diagram of neutral black rings, the method distinguishes the thin and fat branches. The thin branch lies at a local minimum of the radial potential and is stable against the radial deformation considered, whereas the fat branch lies at a local maximum and is unstable~\cite{Elvang:2006dd}. The transition occurs at the cusp where the two equilibrium branches meet, precisely the point at which the reduced angular momentum reaches its minimum. This result accords with the turning-point analysis of Arcioni and Lozano-Tellechea~\cite{Arcioni:2004ww}, but gives a more direct mechanical interpretation of the instability. The conclusion is compatible with later results based on local Penrose inequalities~\cite{Figueras:2011he}. Radial stability nevertheless does not imply complete stability: thin rings can suffer Gregory--Laflamme-type instabilities~\cite{Gregory:1993vy,Hovdebo:2006jy}.

\medskip

Capped black holes admit a natural analogue of this test. Relaxing the condition that removes a conical singularity on their compact rotational axis produces off-equilibrium configurations in which the bubble size varies. The conical defect measures the support required away from equilibrium. Unlike neutral black rings, however, capped black holes possess an $S^3$ horizon, electric charge, two angular momenta, and local magnetic flux. Consequently, the quantities held fixed along the deformation must be chosen with care.
Since capped black holes are cohomogeneity-two solutions with rather complicated metric and gauge fields, a direct analysis of their stability through linear perturbations is technically challenging. 
As a first step toward understanding their dynamical stability, we therefore adapt the Elvang--Emparan--Virmani off-equilibrium method to investigate their response to deformations of the bubble. We compare the resulting mechanical stability criterion with the thermodynamic phase structure of the large- and small-bubble branches found in Ref.~\cite{Suzuki:2024abu}. Although this approach probes only a particular class of symmetry-preserving deformations rather than general gravitational and electromagnetic perturbations, it allows us to examine whether the thermodynamic preference of a given branch is consistent with its mechanical stability.

\medskip
The remainder of this paper is organized as follows. 
In Sec.~\ref{sec:cappedbh}, we summarize the capped black-hole solutions and their relevant physical quantities. In Sec.~\ref{sec:analysis}, we examine the response of the bubble to constrained deformations and discuss its relation to the phase diagram. We conclude in Sec.~\ref{sec:summary}.

\section{Capped black holes}\label{sec:cappedbh}

\begin{figure}[ht]
\includegraphics[width=6cm]{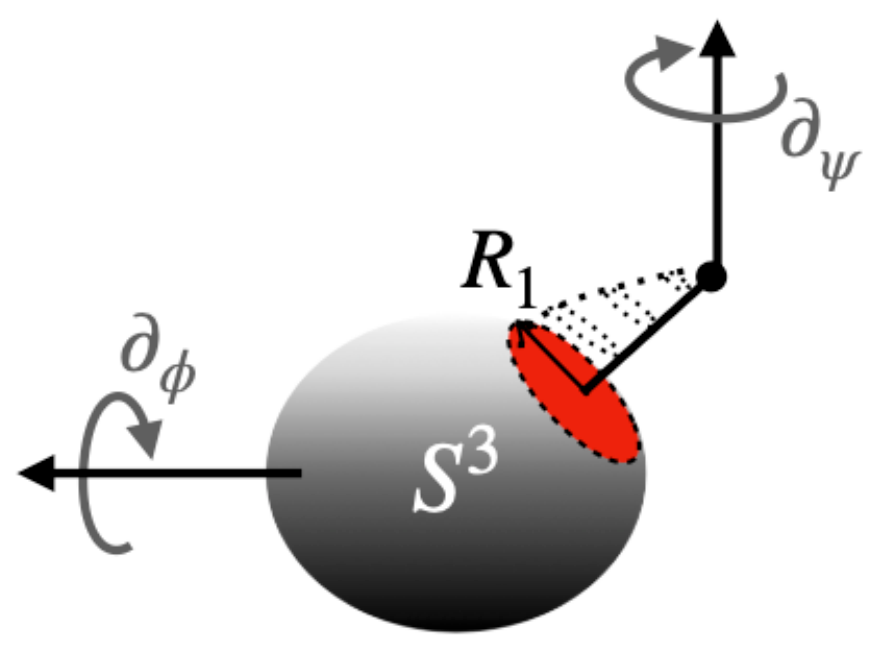}
\caption{A visualization of a capped black hole. The bubble corresponds to the local axis bounded by the horizon and  center. The cross-section between the bubble and horizon has the $S^1$
structure with the radius of $R_1$.}
\label{fig:capimg}
\end{figure}

We begin by briefly reviewing the capped black hole solutions constructed in Ref.~\cite{Suzuki:2024abu}. These are asymptotically flat, stationary and biaxisymmetric solutions of the bosonic sector in five-dimensional minimal ungauged supergravity. As illustrated in Fig.~\ref{fig:capimg}, the spacetime contains a single spherical event horizon with topology $S^3$ and a regular center connected to the horizon by a finite rotational axis, which we refer to as a bubble. This compact axis has the topology of a disk, and its presence gives rise to a nontrivial topology of the domain of outer communication (DOC) on a spatial hypersurface, $[\mathbb{R}^4\#\mathbb{CP}^2]\setminus\mathbb{B}^4$. Unlike conventional spherical black holes, capped black holes therefore possess a nontrivial two-cycle outside the horizon.

\medskip
The solution is characterized by seven parameters $(\ell,\nu,\gamma,a,b,\beta,\alpha)$, where $\ell$ sets the overall length scale, while $\alpha$ and $\beta$ are associated with the Harrison and Ehlers transformations, respectively. The parameters $\ell$, $\nu$ and $\gamma$ are restricted to
\begin{equation}
\ell>0,\qquad 0<\nu<\gamma<1.
\end{equation}
We use the C-metric coordinates $(t,\psi,\phi,x,y)$, where $\psi$ and $\phi$ have periodicity $2\pi$, and
\begin{equation}
-1\leq x\leq 1,\qquad -1/\nu\leq y\leq -1.
\end{equation}
In these coordinates, the event horizon is located at $y=-1/\nu$, while the bubble corresponds to the compact axis $x=1$, extending from the horizon to the center at $(x,y)=(1,-1)$. The complete expressions for the metric and gauge potential are rather lengthy and are therefore relegated to Appendix~A.

\medskip
For the solution to describe a regular capped black hole with an $S^3$ horizon, its parameters must satisfy the following three conditions:
\begin{enumerate}
\item The condition for the absence of Dirac--Misner string singularities:
\begin{equation}
\tanh^3\alpha
=
\frac{(a-b)f_2\tilde{g}_1}
{(1-ab)f_1g_{12}}.
\end{equation}

\item The condition for the horizon topology to be $S^3$:
\begin{equation}
\frac{\Delta}{f_1f_2}
\left(
\frac{ad_1+(1-\gamma)(1+\nu)(1-a^2)c_1}{d_1}
-1
\right)+1=n,
\end{equation}
where $n=\pm1$.

\item The condition for the absence of conical singularities along the bubble:
\begin{equation}\label{eq:conifree}
\left(\frac{\Delta\phi_+}{2\pi}\right)^2
=
\frac{d_1^2f_1^2f_2^2}
{(1-\gamma)^3(1-\nu)^2(1+\nu)(1-a^2)^2\Delta^2}
=1.
\end{equation}
Here, $\partial_{\phi_+}:=\partial_\phi+n\partial_\psi$ is the Killing vector that vanishes on the bubble.
\end{enumerate}

The quantities $\Delta$, $c_i$, $d_i$, $f_i$ and $g_i$ are functions of the solution parameters and are defined in Appendix~A. These three conditions reduce the number of independent parameters from seven to four. Together with the appropriate inequalities ensuring the absence of curvature singularities and closed timelike curves, they determine the regular capped black hole family.

\medskip
In particular, the third condition ensures that the bubble is in mechanical equilibrium without external support. If this condition is relaxed while the other two are maintained, a conical singularity appears along the bubble, characterized by the deficit angle
\begin{equation}\label{def:coni}
\delta=2\pi-\Delta\phi_+.
\end{equation}
Such configurations provide the off-equilibrium family used in Sec.~III to investigate the mechanical stability of capped black holes against deformations of the bubble.

\subsection{Thermodynamics of capped black holes}

We now review the physical quantities and thermodynamic properties of capped black holes. The regular solutions are characterized by four independent conserved quantities: the ADM mass $M$, two angular momenta $J_\psi$ and $J_\phi$, and the electric charge $Q$. The ADM mass and angular momenta $M,J_\psi,J_\phi$ are expressed as
\begin{align}
 M &= (c^2+s^2)   \frac{3  \pi \ell^2 \tilde{v}_0^2  \left(d_1-(1-\nu ) c_3\right)}{8 G_5  (1-\gamma ) (1+\nu )(\gamma-\nu)} \biggr[
f_8^2+\frac{(1+\nu ) c_2^2 \left(f_8^2-f_5^2\right)}{(1-\nu ) (\gamma +\nu ) \left(d_1-(1-\nu )   c_3\right)}\nonum
   &\quad +\frac{(1+\nu ) d_1 \left((1-\gamma ) \left(f_8^2-f_1^2\right)-(1+\nu )   \left(f_8^2-f_2^2\right)\right)}
    {(1-\nu ) (\gamma +\nu ) \left(d_1-(1-\nu ) c_3\right)} \biggr], \label{eq:mass}\\
  J_\psi &= c^3 J^{\rm vac}_\psi+s^3 J^{\rm vac}_\phi , \label{eq:Jpsi}\\
  J_\phi &= c^3 J^{\rm vac}_\phi + s^3 J^{\rm vac}_\psi \label{eq:Jphi},
\end{align}
with $(c,s):=(\cosh \alpha, \sinh \alpha)$ and
\begin{align}
  J^{\rm vac}_\psi &= -\frac{ \pi \ell^3\tilde{v}^3_0 \left(c_3 f_4 g_3\left(d_1-d_2\right) +c_2 f_5 \left(c_1 c_3 f_4 f_{16}-b d_1 f_2 f_{13}\right)\right)}
  {8 G_5 \nu  (1-\gamma   )^2 (\gamma^2-\nu^2)  }, \label{eq:Jpsi-vac}\\
  J^{\rm vac}_\phi &= -\frac{\pi  \ell^3\tilde{v}^3_0 \left(  2 \nu  c_3 f_3 f_1 f_{10}-(2 \nu  c_3 f_3 g_{9}+ d_1 f_1   g_{1})(a-b) (1-\gamma ) (1-\nu )\right)}{4 G_5 (1-\gamma ) (1-\nu^2 ) (\gamma^2-\nu^2)}.\label{eq:Jphi-vac}
\end{align}
Here $\tilde{v_0}^3$ is shown in Eq.~(\ref{eq:def-cfs}).
The electric charge is given by
\begin{align}\label{eq:Qe}
 Q& := \fr{8\pi G_5} \int_S \left( \star F + \fr{\sqrt{3}} F\wedge A\right)\nonum
 & = - \frac{2M \tanh(2\alpha)}{\sqrt{3}},
\end{align}
where $\alpha \to \pm \infty$ corresponds to the BPS limit $|Q|/M \to 2/\sqrt{3}$.

\medskip
In addition to these conserved quantities, capped black holes possess local magnetic quantities associated with the nontrivial topology of the exterior region. In particular, the magnetic flux supported by the bubble contributes to black-hole thermodynamics, even though it is not an independent conserved charge measured at infinity. The capped black hole follows the first law involving the local magnetic flux on the bubble $\cD$, as indicated in Ref.~\cite{Kunduri:2013vka}
\begin{align}
 d M = \frac{\kappa }{8\pi} d A_{\cal H}  + \omega_\psi d J_\psi + \omega_\phi d J_\phi
 + \fr{2} \Phi_H d Q + {\cal Q}_\cD d \Phi_\cD,\label{eq:firstlaw}
\end{align}
and the Smarr formula
\begin{align}
 M = \frac{3\kappa A_{\cal H}}{16\pi}  + \frac{3}{2} \omega_\psi  J_\psi + \frac{3}{2}\omega_\phi J_\phi
 + \fr{2} \Phi_H Q  + \fr{2} {\cal Q}_\cD\Phi_\cD,
\end{align}
where $\kappa$ and $A_{\cal H}$ denote the surface gravity and horizon area, respectively, and $\omega_\psi$ and $\omega_\phi$ are the angular velocities of the horizon. The quantities $\Phi_H$, $\Phi_\cD$ and ${\cal Q}_\cD$ are the electric potential, the magnetic potential and magnetic flux on $\cD$ are defined as
\begin{align}
 \Phi_H &:=
 - i_{v_{\cal H}} A\biggr|_{y=-1/\nu} =
  - (A_t+\omega_\psi A_\psi + \omega_\phi A_\phi)\biggr|_{y=-1/\nu}
   =-\frac{\sqrt{3} c s \left(f_4 g_{13} s (b-a) (\gamma -\nu )-c f_3 g_3
\left(a c_1+\nu -1\right)\right)}{f_4 g_{13} s^3 (b-a) (\gamma -\nu )-c^3 f_3 g_3 \left(a c_1+\nu   - 1\right)}, \\
 \Phi_\cD& := - i_{v_{\rm in}} A \biggr|_{x=1}
  = -(A_\phi+n A_\psi)\biggr|_{x=1}  =-\frac{\sqrt{3} \ell c s \tilde{v}_0 \left(2 c (1-\gamma ) f_2 \nu  \tilde{g}_1 (a-b)-f_1 s \left(c_3 f_4 f_{17}-b c_2 f_5 f_{13}\right)\right)}{2 \nu (1-\gamma )
   f_1 f_2 }, \\
 {\cal Q}_\cD &:= \fr{4}\int_\cD \left[i_{v_H} \star F- \fr{\sqrt{3}} (\Phi-\Phi_{\cal H}) F\right]
  =\sqrt{\frac{3}{2}} \frac{ \pi  \ell s  c b d_1 f_{11} f_{13}  \sqrt{\left(1-a^2\right) \Delta } \sqrt{\gamma ^2-\nu ^2}}{2 \sqrt{1-\gamma } c_3 \left(c^3 f_3 g_3
   \left(a c_1+\nu -1\right)-f_4 g_{13} s^3 (b-a) (\gamma -\nu )\right)},
\end{align}
with $\Phi(y) :=- i_{v_{\cal H}} A |_{x=1} = - (A_t + \omega_\psi A_\psi + \omega_\phi A_\phi) |_{x=1}$, where $v_{\cal H}$ and $v_{\rm in}$ are the rod vectors on the horizon and local axis.
The presence of the additional term ${\cal Q}_\cD d\Phi_\cD$ in the first law distinguishes capped black holes from conventional spherical black holes with trivial exterior topology. In particular, the local magnetic potential may vary even when the horizon area and conserved charges are held fixed. This feature is important when considering deformations of the bubble away from mechanical equilibrium.

\medskip
For the phase diagram of the capped black holes, it is convenient to introduce the dimensionless variables as follows:
\begin{align}\label{eq:dimlessQ}
j_\psi = \frac{4G_5 J_\psi}{\pi r_M^3},\quad
j_\phi = \frac{4G_5 J_\phi}{\pi r_M^3},\quad
a_{\cal H} = \frac{\sqrt{2}A_{\cal H}}{\pi^2 r_M^3},\quad
\phi_\cD := \frac{\Phi_\cD}{r_M},\quad  q_\cD := \frac{{\cal Q}_\cD}{r_M}.
\end{align}
where $r_M:=8G_5M/(3\pi)$. Furthermore, we use
\begin{align}
 \sigma := \tanh \alpha
\end{align}
as the charge parameter.
These dimensionless quantities will be used in the following subsection to describe the phase structure of the large- and small-bubble branches. In Sec.~\ref{sec:analysis}, we investigate the mechanical stability of capped black holes by considering off-equilibrium configurations with fixed horizon area and conserved charges. Since the magnetic potential is not independently fixed along these deformations, its possible contribution must be taken into account when interpreting the resulting stability criterion.

\subsection{Large- and small-bubble branches}
\begin{figure}[th]
\includegraphics[width=7cm]{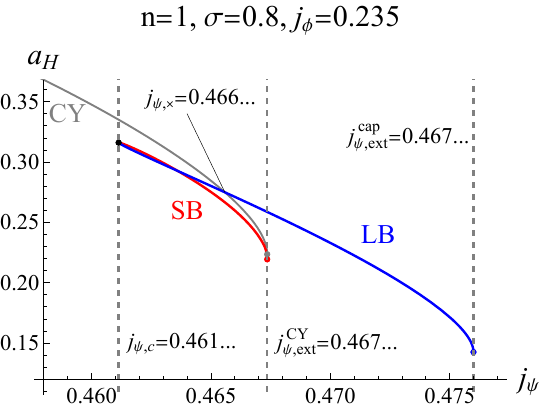}
\caption{
Phase diagram of the capped black holes with $\sigma=0.8$ and $j_\phi=0.235$ in the $(j_\psi,a_H)$ plane, taken from Ref.~\cite{Suzuki:2024abu}.
The blue and red curves represent the large- and small-bubble branches, respectively, while the gray curve corresponds to the Cveti\v{c}--Youm black hole.
The two capped black hole branches merge at the critical point $j_\psi=j_{\psi,c}$, where the angular momentum reaches its minimum.
The Cveti\v{c}--Youm black hole exists for $j_\psi<j_{\psi,{\rm ext}}^{\rm CY}$, where it reaches the extremal limit.
The small- and large-bubble branches terminate at the non-BPS extremal limits $j_\psi=j_{\psi,{\rm ext}}^{\rm CY}$ and $j_\psi=j_{\psi,{\rm ext}}^{\rm cap}$, respectively.
Three distinct black hole solutions coexist for $j_{\psi,c}<j_\psi<j_{\psi,{\rm ext}}^{\rm CY}$, whereas only the large-bubble branch exists for $j_{\psi,{\rm ext}}^{\rm CY}<j_\psi<j_{\psi,{\rm ext}}^{\rm cap}$.
The large-bubble branch has a greater entropy than the Cveti\v{c}--Youm black hole for $j_\psi>j_{\psi,\times}=0.466\ldots$, within their common existence range.
}\label{fig:phase}
\end{figure}
As shown in Ref.~\cite{Suzuki:2024abu}, the capped black holes exhibit discrete nonuniqueness with respect to the four conserved quantities $(M,J_\psi,J_\phi,Q)$. In a certain region of the parameter space, two distinct capped black hole solutions exist with the same conserved quantities. These solutions are referred to as the large-bubble and small-bubble branches, distinguished by the size of the disk-shaped bubble outside the horizon. Although both branches have the same horizon topology $S^3$ and exterior topology $[\mathbb{R}^4\#\mathbb{CP}^2]\setminus\mathbb{B}^4$, they have different local magnetic fluxes and potentials associated with the bubble. Thus, the conserved quantities measured at infinity are insufficient to distinguish these two solutions.

\medskip
To characterize the two branches, we introduce the dimensionless bubble area
\begin{align}
a_\cD:=\frac{A_\cD}{2\pi r_M^2},
\end{align}
where $A_\cD$ denotes the area of the disk-shaped bubble. The large-bubble branch has a larger value of $a_\cD$ than the small-bubble branch for the same conserved quantities. As demonstrated in Ref.~\cite{Suzuki:2024abu}, the two branches meet at a critical curve in the phase diagram, where the angular momentum $j_\psi$ reaches its minimum for fixed $\sigma$ and $j_\phi$. In the region where both branches coexist, the Cveti\v{c}--Youm black hole with the same conserved quantities also exists, giving rise to three distinct black hole solutions with identical asymptotic charges.
The thermodynamic properties of these solutions can be compared through their horizon areas, or equivalently their Bekenstein--Hawking entropies. In particular, for the representative phase with $(\sigma,j_\phi)=(0.8,0.235)$, the critical curve separating the large- and small-bubble branches occurs at $j_\psi=j_{\psi,c}=0.461\ldots$ (Fig.~\ref{fig:phase}). The large-bubble branch becomes thermodynamically favored over the Cveti\v{c}--Youm black hole at $j_\psi=j_{\psi,\times}=0.466\ldots$, where their horizon areas coincide. For $j_{\psi,c}<j_\psi<j_{\psi,\times}$, the Cveti\v{c}--Youm black hole has the larger entropy, whereas for $j_\psi>j_{\psi,\times}$, the large-bubble branch has the larger entropy wherever both solutions exist. The small-bubble branch has a smaller entropy than the Cveti\v{c}--Youm black hole throughout the coexistence region, although it can have a larger entropy than the large-bubble branch near the critical curve.

\medskip
These results show that the thermodynamic preference among the black hole solutions depends on the size of the bubble and the angular momenta. In particular, a sufficiently large bubble can make a capped black hole thermodynamically more favorable than the corresponding Cveti\v{c}--Youm black hole. However, thermodynamic preference does not necessarily imply dynamical stability. It is therefore important to investigate whether the large- and small-bubble branches are stable against deformations of the bubble. We address this question in Sec.~\ref{sec:analysis} by applying the effective mechanical approach of Elvang, Emparan, and Virmani.

\subsection{Extension of the parameter space}

As discussed in Ref.~\cite{Suzuki:2024abu}, the parameter space of capped black holes with $n=1$ cannot be fully covered by solutions with real parameters. In particular, the phase diagram obtained by imposing the regularity conditions for $n=1$ covers only part of the physically allowed region. The remaining region can be obtained from the $n=-1$ solutions through a discrete transformation, without introducing complex parameters.

\medskip
The $n=1$ and $n=-1$ solutions are related by the simultaneous reversal of the time and angular coordinates,
\begin{align}
(t,\psi)\longrightarrow(-t,-\psi).
\end{align}
This transformation preserves the field equations of five-dimensional minimal supergravity, including the Chern--Simons term, and maps a solution with $(n,\sigma)$ to one with $(-n,-\sigma)$. Under this transformation, the conserved quantities change as
\begin{align}
(M,J_\psi,J_\phi,Q)
\longrightarrow
(M,J_\psi,-J_\phi,-Q).
\end{align}
Thus, the two families are physically equivalent up to the reversal of the signs of the electric charge and one angular momentum.
To construct the complete phase diagram for a given charge-to-mass ratio, we can therefore combine the $n=1$ solutions with the appropriately transformed $n=-1$ solutions. In particular, the missing region of the $n=1$ phase with $\sigma=0.8$ can be obtained from the $n=-1$ solutions with $\sigma=-0.8$. As shown in Ref.~\cite{Suzuki:2024abu}, the two regions overlap and describe identical physical solutions in the overlapping domain. Their combination provides a continuous extension of the physical phase diagram while keeping all the solution parameters real.

\medskip
In the following analysis, we consider the capped black hole phases obtained by this extension, focusing on the large- and small-bubble branches at fixed $\sigma=0.8$. This allows us to examine their mechanical stability over the relevant parameter region, including the large-bubble branch beyond the range in which the corresponding Cveti\v{c}--Youm black hole exists.

\section{Dynamical analysis of capped black holes}\label{sec:analysis}

Following the approach developed by Elvang, Emparan, and Virmani for the stability analysis of black rings, we investigate the mechanical stability of capped black holes against deformations of the bubble. To this end, we consider a family of off-shell configurations obtained by relaxing the condition for the absence of conical singularities along the bubble, while keeping the other regularity and topology conditions unchanged. The resulting configurations possess a conical deficit given by Eq.~(\ref{def:coni}), which can be interpreted as an external force required to maintain the bubble away from mechanical equilibrium. The corresponding tension $\tau$ is proportional to the conical deficit and vanishes for regular on-shell solutions.

\medskip
To examine the response to an adiabatic deformation\footnote{Elvang, Emparan, and Virmani~\cite{Elvang:2006dd} considered off-equilibrium deformations of black rings with either the mass $M$ and angular momentum $J$ or the horizon area $A_{\cal H}$ and angular momentum $J$ held fixed. In this paper, we focus on the latter, corresponding to an adiabatic deformation.} of the bubble, we consider an off-shell family in which the horizon area $A_{\cal H}$, two angular momenta $J_\psi$ and $J_\phi$, and electric charge $Q$ are held fixed. These conditions leave one independent parameter that characterizes the deformation away from equilibrium. Note that the dimensionless quantities introduced in Eq.~(\ref{eq:dimlessQ}) are not necessarily constant along this family, since we fix the horizon area rather than the ADM mass. We characterize the deformation by the size of the $S^1$ at the junction between the bubble and the horizon, located at $(x,y)=(1,-1/\nu)$. Following the notation of the black ring analysis, we introduce the corresponding quantity $R_1$ (defined as $R_+$ in Ref.~\cite{Suzuki:2024abu}) as
\begin{align}
R_1 := 2\pi \sqrt{g_{\psi\psi}(x=1,y=-1/\nu)}.
\end{align}
We denote its value for a regular on-shell solution by $R_1^{\rm eq}$.

\medskip
For an equilibrium configuration, the conical deficit vanishes, and hence $\tau(R_1^{\rm eq})=0$. By slightly varying $R_1$ away from $R_1^{\rm eq}$ while keeping $(A_{\cal H},J_\psi,J_\phi,Q)$ fixed, we can determine whether the system tends to return to equilibrium or move further away from it. In the effective force-balance interpretation, the stability is determined by the sign of the derivative $\tau'(R_1^{\rm eq})$. If $\tau'(R_1^{\rm eq})<0$, the deformation requires an external force opposing the displacement, indicating a restoring response and hence mechanical stability. Conversely, if $\tau'(R_1^{\rm eq})>0$, the external force acts against the tendency of the system to move further away from equilibrium, indicating mechanical instability. Thus, the sign of $\tau'(R_1^{\rm eq})$ provides an effective criterion for stability against this particular deformation of the bubble. Below, we set $G_5=1$.

\begin{figure}[th]
\includegraphics[width=7cm]{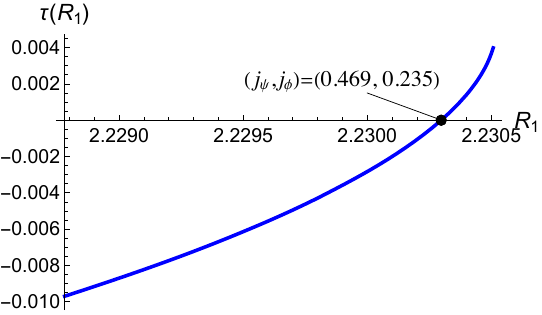}\hspace{5mm}
\includegraphics[width=7cm]{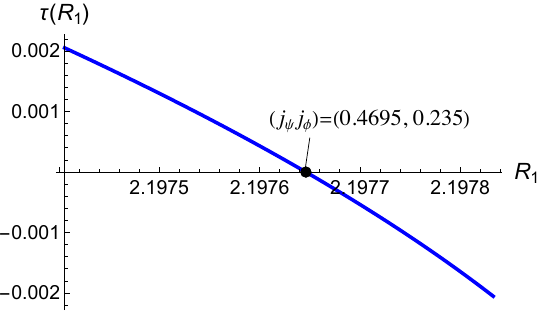}
\caption{Gradients of effective potentials for off-shell families around the on-shell phase for $(\sigma,j_\psi,j_\phi)= (0.8, 0.469, 0.235)$ and $(0.8,0.4695, 0.235)$, from the left to the right, respectively. The black dots denote the on-shell phase $R_1=R_1^{\rm eq}$. }\label{fig:sample}
\end{figure}

\medskip
We now focus on the on-shell phase with $\sigma=0.8$ and $j_\phi=0.235$, for which the thermodynamic phase structure was investigated in Ref.~\cite{Suzuki:2024abu}. In this phase, the large-bubble branch becomes thermodynamically preferred over both the small-bubble branch and the Cveti\v{c}--Youm black hole for $j_\psi>j_{\psi,\times}:=0.466\ldots$, where the comparison with the latter is restricted to the region in which both solutions exist. It is therefore interesting to examine whether the thermodynamically preferred large-bubble configurations are also mechanically stable against deformations of the bubble.
In Fig.~\ref{fig:sample}, we plot the tension $\tau$ as a function of $R_1$ for two representative on-shell configurations with $(j_\psi,j_\phi)=(0.469,0.235)$ and $(0.4695,0.235)$. The black dots indicate the equilibrium configurations satisfying $\tau(R_1^{\rm eq})=0$. For the former configuration, the tension has a positive slope at equilibrium, $\tau'(R_1^{\rm eq})>0$, indicating mechanical instability against bubble-size deformations. In contrast, the latter configuration has $\tau'(R_1^{\rm eq})<0$, indicating a restoring response and mechanical stability. These results suggest that the mechanical stability of the large-bubble branch depends on the angular momentum, even within the region where it is thermodynamically preferred.

\begin{figure}[th]
\includegraphics[width=8cm]{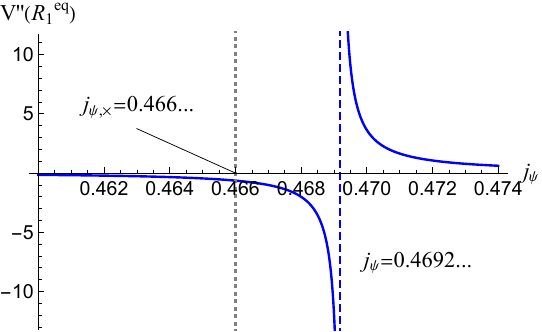}
\caption{$V''(R_1^{\rm eq})=\tau'(R_1^{\rm eq})$ for $(\sigma, j_\phi)= (0.8,0.235)$ phases. The threshold for the dynamical stability and thermodynamical stability are given by $j_\psi = 0.4692\ldots$ and $j_{\psi, \times} = 0.466\ldots$, respectively.}
\label{fig:thres}
\end{figure}

\medskip
To examine the transition between these two behaviors, we calculate $V''(R_1^{\rm eq})=-\tau'(R_1^{\rm eq})$ along the large-bubble branch with $(\sigma,j_\phi)=(0.8,0.235)$. The result is shown in Fig.~\ref{fig:thres}. We find that the sign of $V''(R_1^{\rm eq})$ changes at $j_\psi=0.4692\ldots$, which separates the mechanically unstable and stable regions within the present effective approach. For $j_\psi<0.4692\ldots$, the equilibrium configurations have $V''(R_1^{\rm eq})<0$ or $\tau'(R_1^{\rm eq})>0$ and are therefore mechanically unstable, whereas for $j_\psi>0.4692\ldots$, they have $V''(R_1^{\rm eq})>0$ or $\tau'(R_1^{\rm eq})<0$ and are mechanically stable.
Interestingly, this threshold is close to, but does not coincide with, the thermodynamic threshold $j_{\psi,\times}=0.466\ldots$, at which the entropy of the large-bubble branch becomes equal to that of the Cveti\v{c}--Youm black hole. Consequently, in the narrow region $0.466\ldots<j_\psi<0.4692\ldots$, the large-bubble branch is thermodynamically preferred but remains mechanically unstable against the bubble-size deformation considered here. For larger angular momentum, the large-bubble branch is both thermodynamically preferred, where the comparison is applicable, and mechanically stable against this deformation.

\medskip
The discrepancy between these two thresholds may reflect the limitations of the effective approach. In particular, unlike the neutral black ring, the capped black hole possesses local magnetic quantities associated with the nontrivial exterior topology. As discussed in Sec.~II A, the magnetic potential $\Phi_\cD$ contributes to the first law but is not independently fixed along our off-shell deformation. Its variation may therefore affect the effective force balance. Moreover, the present analysis probes only a restricted class of stationary, symmetry-preserving deformations and does not constitute a full linear perturbation analysis of the coupled gravitational and electromagnetic fields. Nevertheless, the results provide evidence that the mechanical stability of capped black holes is closely related to their thermodynamic phase structure, while revealing a region in which the two criteria do not agree.

\section{Summary}\label{sec:summary}

In this paper, we have investigated the mechanical stability of five-dimensional capped black holes in minimal ungauged supergravity~\cite{Suzuki:2024abu} by adapting the effective off-equilibrium approach developed by Elvang, Emparan, and Virmani for neutral black rings~\cite{Elvang:2006dd}. By relaxing the condition for the absence of conical singularities along the disk-shaped bubble connecting the $S^3$ horizon to the center, we constructed one-parameter families of stationary, biaxisymmetric off-equilibrium configurations with fixed horizon area $A_{\cal H}$ and conserved charges $(J_\psi,J_\phi,Q)$. We characterized the deformation by the size $R_1$ of the $S^1$ at the junction between the horizon and the bubble, and examined the sign of the derivative $\tau'(R_1^{\rm eq})$ of the effective tension $\tau(R_1)$ at equilibrium. For the representative phase with $(\sigma,j_\phi)=(0.8,0.235)$, we found that $\tau'(R_1^{\rm eq})<0$ for $j_\psi>0.4692\ldots$, indicating a restoring response to bubble-size deformations on the large-bubble branch. In contrast, configurations with smaller $j_\psi$, including those on the small-bubble branch, exhibit $\tau'(R_1^{\rm eq})>0$, suggesting mechanical instability against such deformations.

\medskip
Comparing these results with the thermodynamic phase structure obtained in Ref.~\cite{Suzuki:2024abu}, we found that the two stability criteria are largely consistent but do not coincide near the transition. The large-bubble branch becomes thermodynamically favored over the Cveti\v{c}--Youm black hole at $j_{\psi,\times}=0.466\ldots$, whereas the mechanical stability criterion changes at a slightly larger angular momentum, $j_\psi=0.4692\ldots$. Thus, within the narrow interval $0.466\ldots<j_\psi<0.4692\ldots$, the large-bubble branch is thermodynamically preferred but exhibits an unstable response to bubble-size deformations in our effective analysis. This discrepancy may arise from the limitations of the present approach. First, the method relies on an effective force-balance interpretation of the conical tension and does not constitute a complete linear perturbation analysis of the coupled gravitational and electromagnetic fields. 
Second, the choice of physical quantities held fixed along the off-equilibrium deformation may affect the stability criterion. In Ref.~\cite{Elvang:2006dd}, Elvang, Emparan, and Virmani also investigated the radial stability of dipole black rings, fixing not only the horizon area and angular momentum but also the dipole charge, which is a local charge rather than a conserved charge measured at infinity. Similarly, in our case, it would be natural to fix the local magnetic flux ${\cal Q}_\cD$ in addition to the horizon area $A_{\cal H}$, two angular momenta $(J_\psi,J_\phi)$, and electric charge $Q$. However, the currently known family of regular capped black holes has only four independent parameters, although a more general five-parameter family with an additional independent local magnetic degree of freedom may exist. Relaxing the conical regularity condition introduces one additional parameter, but the resulting five-parameter off-equilibrium family does not have sufficient freedom to vary the bubble size while keeping all five quantities $(A_{\cal H},J_\psi,J_\phi,Q,{\cal Q}_\cD)$ fixed. Consequently, the local magnetic flux generally varies together with the bubble size along our deformation. Since the local magnetic flux ${\cal Q}_\cD$ and magnetic potential $\Phi_\cD$ contribute an additional work term ${\cal Q}_\cD d\Phi_\cD$ to the first law~\cite{Kunduri:2013vka,Suzuki:2024abu}, this variation may affect the effective force balance and the resulting stability criterion. Constructing a more general capped black hole solution with an additional independent parameter would therefore be important for a more complete stability analysis and for clarifying the discrepancy between the mechanical and thermodynamic thresholds.

\medskip
Our results suggest that the size of the exterior bubble plays an important role in the mechanical stability of capped black holes. In particular, configurations with sufficiently large bubbles exhibit a restoring response, possibly reflecting a balance between gravitational attraction, rotational effects, and the magnetic flux supported by the nontrivial exterior topology. The correlation between bubble size and local magnetic flux found in Ref.~\cite{Suzuki:2024abu} further suggests that the magnetic field may contribute to the stabilization mechanism. Conversely, configurations with smaller bubbles exhibit an unstable response, which may be interpreted as a tendency for the center to move either toward or away from the horizon. If the bubble contracts sufficiently, the center could eventually be engulfed by the horizon, potentially leading to a topologically trivial spherical black hole such as the Cveti\v{c}--Youm solution. Alternatively, an expanding bubble might drive the system toward a configuration on the mechanically stable large-bubble branch. These possible outcomes remain speculative, since the present analysis does not describe the nonlinear time evolution of the spacetime. Establishing whether such processes actually occur, as well as determining stability against general gravitational and electromagnetic perturbations, will require further investigations using linear perturbation theory or numerical relativity.

\section*{Acknowledgement}
R.S. was supported by JSPS KAKENHI Grant Number JP24K07028. 
We thank Roberto Emparan for his insightful comment at the Nagoya workshop on General Relativity, which motivated the present work.

\appendix

\section{Metric and gauge field of capped black holes}
The exact solutions for the metric and gauge field are given as follows
\begin{align}
&ds^2 = - \frac{H(y,x)}{D^2H(x,y)} (dt+\Omega'_\psi(x,y) d\psi + \Omega'_\phi(x,y)d\phi)^2+\frac{D}{H(y,x)}\left[F(y,x)d\psi^2-2J(x,y)d\psi d\phi-F(x,y)d\phi^2\right]\nonum
&\quad + \frac{\ell^2 D H(x,y)}{4(1-\gamma)^3(1-\nu^2)(1-a^2)\Delta (x-y)^2}\left(\frac{dx^2}{G(x)}-\frac{dy^2}{G(y)}\right),
\label{eq:metricsol}
\end{align}
and the gauge field
\begin{align}\label{eq:gaugesol}
&A = \frac{\sqrt{3}cs}{DH(x,y)} \left[ (H(x,y)-H(y,x))dt \right.\nonum
&\hspace{2cm} \left.- (c H(y,x) \Omega_\psi(x,y)-s H(x,y) \Omega_\phi(y,x))d\psi
- (c H(y,x) \Omega_\phi(x,y)-s H(x,y) \Omega_\psi(y,x))d\phi\right],
\end{align}
with
\begin{align}
D &:= \frac{c^2 H(x,y)-s^2 H(y,x)}{H(x,y)},\\
\Omega_\psi'(x,y) &:= c^3 \Omega_\psi(x,y)-s^3 \Omega_\phi(y,x),\\
\Omega_\phi'(x,y) &:= c^3\Omega_\phi(x,y)-s^3\Omega_\psi(y,x),
\end{align}
where the parameter $\alpha$ induced by the Harrison transformation appears as $(c,s):=(\cosh\alpha,\sinh\alpha)$.
The metric functions become
\begin{align}
\label{eq:defGx}
G(u) &= (1-u^2)(1+\nu u),\\
 H (x,y) &=(1+y)^2 \biggr[ \nu  d_1 f_7^2 (1-\nu )  \left(1-x^2\right) \left(2 (\gamma -1) \nu +c_3\right)+ 2 c_3 c_1^2 f_6^2 (\gamma -\nu) (\nu  x+1)^2 \nonum
&\quad  -(\gamma -\nu ) (1-\nu )  \left(c_1^2 c_3 f_6^2-2 (1-\gamma ) \nu  \left(c_1-b (1-\nu   )\right){}^2 f_8^2\right) (1-x) (1+x \nu )\biggr]\nonum
&  -(1+y)  \biggr[ d_5 g_6 (1-x)^2  +d_6 g_7 \left(1-x^2\right)    +2(1-\nu)^{-1} d_6  g_8(1+x)  (1+x \nu )  \biggr] \nonum
& + 4 \left(1-a^2\right) (1-x) (1-\gamma )^3 (1-\nu )^4 \Delta-4 (1+x) (1-\gamma ) (1-\nu )^2 (1+\nu ) d_1 f_2^2+2 \left(1-x^2\right) (1-\gamma ) (1-\nu
   )^2 c_2^2 f_5^2,  \label{eq:Hxy}\\
F(x,y)&=\frac{\ell^2 \tilde{v}_0^2(1-\gamma)}{(\gamma^2-\nu^2) (x-y)^2}\biggr[
4 (1+y \nu ) G(x) \left\{ \left(1-a^2\right)^2 (-1+y) (1-\gamma )^3 (1-\nu )^3 \Delta^2-(1+y) d_1^2 f_1^2 f_2^2\right\}\nonum
&+4 (1+x) (1+x \nu )  G(y) \left((1-a b) (\gamma -\nu ) (1+\nu ) c_1 -(1-\nu ) c_2 \right){}^2 g_{5}^2\nonum
&+ \nu^{-1} (1-\nu )^3 (\gamma -\nu ) \biggr\{\left(y^2-1\right) G(x) c_3^2 f_3^2 f_4^2+\left(1-x^2\right) G(y) d_3^2 g_2^2\biggr\}\nonum
& + G(x) G(y) \biggr\{\frac{x (\gamma -\nu ) (c_1 c_3f_3 f_6-b d_1f_1f_7)^2 }{1-\gamma }-(a-b)^2 y (1-\gamma ) (\gamma -\nu ) c_2^2
   f_5^2 f_8^2+\frac{(1-a^2) d_4 \Delta g_4}{\nu }\biggr\}   
\biggr],\\
J(x,y)& =  \frac{ \ell^2 \tilde{v}_0^2 (1-\gamma)(1+x)(1+y)}{(\gamma^2-\nu^2)(x-y)}
\biggr[4 d_1 f_1 f_2 g_{5} \biggr\{(1-a b) (\gamma -\nu ) (1+\nu ) c_1 -(1-\nu ) c_2 \biggr\} (1+x \nu ) (1+y \nu ) \nonum
& - (1-x) (1-y) (\gamma -\nu ) \biggr\{(a-b) (1+x \nu ) (1+y \nu ) c_2 f_5 f_8 \left(c_1 c_3 f_3 f_6 -b d_1 f_1 f_7 \right) 
+(1-\nu )^3 c_3   d_3 f_3 f_4 g_2\biggr\}
\biggr],\\
\Omega_\psi (x,y)&= \frac{\ell \tilde{v}_0 (1+y)}{  H (y,x)}\biggr[
\nu^{-1}c_2 f_5 \left(c_1 c_3 f_4 f_{16}-b d_1 f_2 f_{13}\right)  (1-x) (1-\nu ) (1+x \nu ) (1+y \nu ) \nonum
&+ (1+y \nu ) \left\{(1+x) (1+x \nu ) c_1 c_3 f_2 f_9 f_{10}-\frac{1}{2} b \left(1-x^2\right) (\gamma -\nu ) (1-\nu ) c_3 f_4 f_{10} f_{12}\right\}\nonum
&-2 (1+x) (1-\nu ) (1+x \nu ) d_1 f_2 f_{11}  f_{15} \left(c_3-(1-a b) (1-\gamma ) (1+\nu ) \right)\nonum
&+\nu^{-1} c_3 \left(d_1-d_2\right) f_4 g_3(1-x) (1-\nu )^2 (1+x \nu ) +c_3 d_2 f_4 g_{10} (1-\nu )^2\left(1-x^2\right) 
 \biggr],\\
\Omega_\phi(x,y) &= \frac{\ell \tilde{v}_0 (1+x)}{ H (y,x)}\biggr[
b (1+x) (1+y) (1+y \nu ) d_1 d_2 f_1 f_{13} f_{14}\nonum
& +\frac{(1+x) \left( 1-y^2\right) (1-\nu ) \nu  c_3 \left(b (1+\nu ) d_1-2 (a-b) (1-\gamma )^2 (1-\nu ) \nu \right) f_3 g_{11}}{1+\nu }\nonum
&+\frac{(y-1) (1-\gamma ) (1-\nu ) \nu  (1+y \nu + x (1+y (4-3 \nu ))) c_3 f_1 f_3 f_{10}}{1+\nu }\nonum
&+\frac{2 (a-b) (1-\gamma )^2 \left((y-1) (x+y) (1-\nu )^3 \nu  c_3 f_3 g_{9}+2 (1+x \nu ) (1+y \nu )^2 d_1 f_1 g_{1}\right)}{1+\nu }
\biggr],
\end{align}
where 
\begin{align}\label{eq:def-cfs}
\begin{split}
&\tilde{v}_0 := \frac{v_0}{\sqrt{\Delta}} := \sqrt{\frac{2(\gamma^2-\nu^2)}{(1-a^2)(1-\gamma)\Delta}},\\
&c _1 :=(1-\gamma) a+(\gamma-\nu) b ,\\
&c _2 := 2 a (1-\gamma ) \nu +b (\gamma -\nu ) (1+\nu ),\\
&c _3 := 2   (1-\gamma ) \nu +b^2 (\gamma -\nu ) (1+\nu ),\\
&d_1 := (\nu +1) c _1^2-(1-\gamma ) (1-\nu )^2,\\
&d_2:= b (\nu +1) c _1 (\gamma -\nu )+2\nu (1-\gamma )   (1-\nu ) ,\\
&  d_3 := \left(a^2-1\right) b (\gamma -1) (\nu +1)-a c _3,\\
&d_4 := b^2 (\gamma -\nu )   \left[(\nu +1)^2 c _1^2 \left(-3 (1-\gamma ) \nu -\nu ^2+1\right)-(1-\gamma ) (1-\nu )^4 (2 \nu +1)\right]\\
&\quad +(1-\gamma   ) \left[\left((1-\nu ) c _2-2 \nu ^2 c _1\right)^2-4 \nu ^2 c _1^2 \left(-\gamma  (\nu +2)+3 \nu
   ^2+1\right)\right],\\
& d_5 := (1-\gamma ) (1-\nu )^3 [(\gamma -3 \nu ) \left(b^2 (\nu -1) (\gamma -\nu )-c_1^2\right)
-2 b c_1 (3 \nu -1) (\gamma -\nu )],\\
& d_6 := c_1(1-\gamma ) (1-\nu) \left(1-\nu ^2\right) \left(c_2-(1-\gamma ) (a-b) (\gamma -\nu )\right),\\
&\Delta := f_8^2 - \frac{d_1(f_1^2-f_8^2)}{(1-a^2)(1-\gamma)(1-\nu^2)}+\frac{c_3 (f_3^2-f_8^2)}{(1-a^2)(1-\gamma)(1+\nu)},
   \end{split}
\end{align}
and the metric depends on the parameter $\beta$ induced by the Ehlers transformation through coefficients $\{ f_i\}_{i=1,\dots 16}$ and $\{ g_i\}_{i=1,\dots 11}$, which are quadratic and quartic polynomials of $\beta$ presented in the appendix of Ref.~\cite{Suzuki:2024abu}, respectively.

\medskip
We assume that the coordinates $(t,\psi,\phi,x,y)$ run in the ranges,
\begin{eqnarray}
-\infty < t <\infty, \quad 0\leq \psi\le 2\pi, \quad 0\le \phi \leq 2\pi, \label{eq:tphipsirange}
\end{eqnarray}
and
\begin{align}
 -1 \leq x \leq 1,\quad -1/\nu \leq y \leq -1. \label{eq:xyrange}
\end{align}
The solution is described by seven parameters $(\ell,\nu,\gamma,a,b,\beta,\alpha)$, among which the parameters $\ell,\nu,\gamma$, are assumed to lie within the following range 
\begin{align}\label{eq:rangenugam}
\ell>0,\quad  0 < \nu < \gamma < 1,
\end{align}

\subsection{Boundary of the coordinates}
The boundary of the region the outside the horizon~(\ref{eq:xyrange}) is separated into the following parts
\begin{itemize}
\item[(i)] infinity $\partial \Sigma_\infty 
= \{(x,y)|x\to y\to -1 \}$,
\item[(ii)] the $\phi$-rotational axis $\partial \Sigma_\phi=\{(x,y)|x=-1,-1/\nu<y<-1\}$,
\item[(iii)] the $\psi$-rotational axis $\partial \Sigma_\psi=\{(x,y)|-1<x<1,y=-1\}$,
\item[(iv)] the inner axis (bubble) $\partial \Sigma_{\rm in}=\{(x,y)|x=1,-1/\nu<y<-1\}$,
\item[(v)] the horizon $\partial \Sigma_{\cal H}=\{(x,y)|-1<x<1,y=-1/\nu\}$.
\end{itemize}
$\partial \Sigma_{\infty}$ corresponds to the asymptotic infinity.
$\partial\Sigma_\psi$ and $ \partial\Sigma_\phi$ are the $\psi$ and $\phi$ rotational axes where the Killing vectors $\partial_\psi$ and $\partial_\phi$ vanish, respectively.
These axes possess no conical singularity, under to the periodicities of $\psi$ and $\phi$ specified in Eq.~(\ref{eq:tphipsirange}). 

\medskip
The inner axis $ \partial\Sigma_{\rm in}$ corresponds to the points where the Killing vector 
$v_{\rm in} = \left(v_{\rm in}^t, v_{\rm in}^{\psi}  ,1 \right)$ vanishes, 
where
\begin{align}
v_{\rm in}^t &= \ell \tilde{v}_0 \left( \frac{c^3 \tilde{g}_1(a-b)}{f_1} - \frac{s^3g_{12}(1-ab)}{f_2}\right),\label{eq:vint}\\
 v_{\rm in}^{\psi} &=\frac{\Delta}{f_1f_2}\left(\frac{ad_1+(1-\gamma)(1+\nu)(1-a^2)c_1}{d_1}-1\right)+1,\label{eq:vinpsi}
\end{align}
For the absence of Dirac-Misner string singularities, one must require $v_{\rm in}^t=0$ and for the horizon of $L(n,1)$ topology, $v_{\rm in}^\psi = n$ with an integer $n$. $\partial \Sigma_{\rm in}$ becomes a axis of rotation with the angular coordinate $\partial:=\partial_\phi+n\partial_\psi$ provided that these conditions and the conical free condition~(\ref{eq:conifree}) hold.

\medskip
$\partial \Sigma_{\cal H}$ corresponds to
 a Killing horizon with the surface gravity
\begin{align}
\kappa 
  =   \frac{2 \sqrt{2}\sqrt{1-\gamma}(\gamma-\nu)^{3/2} \sqrt{\nu(1+\nu)} (\gamma+\nu)  }{\ell c_3  \tilde{v}_0^3 \left(c^3 \left(a c_1-1+\nu   \right) f_3 g_3+(a-b) s^3   (\gamma -\nu ) f_4 g_{13}\right)  },
\end{align}
and the horizon angular velocities
 $v_{\cal H}=(1,\omega_\psi,\omega_\phi)$:
\begin{align}
&\omega_{\psi} := -\frac{(\gamma -\nu )  f_3
   f_4}{\ell \tilde{v}_0 \left(c^3 \left(a   c_1-1+\nu \right) f_3 g_3+s^3(a-b)    (\gamma -\nu ) f_4 g_{13}\right)  },\\
&    \omega_{\phi} :=\frac{(\gamma -\nu ) d_3 
   g_2}{\ell \tilde{v}_0 c_3 \left(c^3 \left(a   c_1-1+\nu \right) f_3 g_3+s^3(a-b)    (\gamma -\nu ) f_4 g_{13}\right) }. 
   \end{align}
   The area of the horizon is given by
   \begin{align}
        A_{\cal H} &= 8\pi^2 \ell^2 \nu \kappa^{-1}.
   \end{align}

\section{Coefficients $f_i$ and $g_i$}\label{sec:fi-gi}
The explicit forms of the coefficients $f_i$ and $g_i$ are shown below. 

\subsection{$f_1,\dots,f_{19}$}
Every $f_i$ is a quadratic function of $\beta$. $f_i$ for $16\leq i\leq 19$ appears only in the expressions of $g_i$.
\begin{align}
 f_1& = 1+2( a- b) \beta +\frac{\beta ^2}{\gamma^2 -\nu^2 } \biggr[(a-b)^2 \gamma ^2-(1-a)^2 \gamma  (1+2 b+(3+2 b) \nu )\nonum
&\quad\quad+\nu  \left((1-a)^2 (3+2 b)+\left(1-2 a+2 \left(1-a+a^2\right) b-b^2\right) \nu \right)\biggr],\\
 f_2 &= 1+2(1- a b) \beta +\frac{\beta ^2}{\gamma^2 -\nu^2 } \biggr[ \left((2-a) a-2 \left(1-a+a^2\right) b-(1- 2 a) b^2\right) \gamma ^2\nonum
&\quad \quad +(1-a)^2 \gamma  (1+2 b+(3+2 b) \nu   )-\nu  \left((1-a)^2 (3+2 b)+(1-b) (1+(1-2 a) b) \nu \right)\biggr],\\
 f_3 &= 1+2( a- b) \beta +\frac{\beta ^2}{\gamma^2 -\nu^2 } \biggr[ (a-b)^2 \gamma ^2-2 (1-a)^2 (1+a)+(1-a)^2 (1-2 a+2 b) \nu \nonum
&\quad\quad+ \left(1-2 a+2 \left(1-a+a^2\right)   b-b^2\right) \nu ^2+(1-a)^2 \gamma  (1+2 a-2 b-(1-2 a+2 b) \nu )\biggr],\\
 f_4 &= 1- \frac{2 \beta}{\gamma -\nu }  \left(a^2-1-a (a-b) \gamma +\nu(1 -a b) \right)+\frac{\beta ^2}{\gamma^2 -\nu^2 } \biggr[ 2 (1-a)^2 (1+a)-(1-2 a) (a-b)^2 \gamma   ^2\nonum
&\quad \quad -(1-a) (1-5 a+4 b) \nu -\left(1-2 a b-b^2+2 a b^2\right) \nu ^2-(1-a) \gamma  \left(1-a-4 a^2+4 a b-(1 -5 a  +4 b) \nu   \right)\biggr],\\
 f_5& = 1   - \frac{2 \beta }{c_2} \left(2 a   (-1+\gamma ) \nu +a b^2 (\gamma -\nu ) (1+\nu )+b \left(-1+a^2-a^2 \gamma -\left(2+a^2\right) (-1+\gamma ) \nu +\nu ^2\right)\right)\nonum
& \quad +\frac{\beta ^2}{(\gamma^2 -\nu^2 )  c_2} \biggr[ b \gamma  \left(2 (1-a)^2 (1+a)+(1-a) \left(-1+a+4 a^2-4 a b\right) \gamma +(-1+2 a) (-a+b)^2 \gamma ^2\right)\nonum
& \quad +\nu \biggr\{   \left(2 \left(-2+a+6 a^2-4 a^3\right)+\left(4-20 a+17 a^2-6   a^3\right) b+4 \left(2-3 a+2 a^2\right) b^2+(1-2 a) b^3\right) \gamma ^2\nonum
& \quad \quad 
+(-a+b)^2 (-4+2 a-b+2 a b) \gamma ^3-2   (1-a)^2 (1+a) (2+b)+2 (1-a)^2 \left(4+5 a+(-1+3 a) b-2 b^2\right) \gamma\biggr\} \nonum
& \quad    +  \nu ^2 \biggr\{  (1-a)   \left(2 \left(2-3 a+a^2\right)+\left(3-9 a+2 a^2\right) b +4 b^2\right)\nonum
& \quad \quad +\left(4 (a-2) (1-a)^2+\left(-10+26 a-21 a^2+4 a^3\right) b-2   \left(4-7 a+2 a^2\right) b^2+(1-2 a) b^3\right) \gamma\nonum
& \quad \quad +\left(2 (2-a) (1-a)^2+\left(5-14 a+10 a^2-2 a^3\right) b+\left(4-6 a+4 a^2\right)   b^2+(1-2 a) b^3\right) \gamma ^2\biggr\}\nonum
& \quad   - \left(2 a-\left(6-6 a+5 a^2\right) b+4 a b^2+(1-2 a) b^3\right) (1-\gamma ) \nu ^3+(1-b) b (1+(1-2 a) b) \nu ^4 \biggr],\\
 f_6&= 1-\frac{2 \beta}{(\gamma -\nu ) (1+\nu ) c_1}  \biggr[ a^2-1+\left(2-2 a+a^2+b-2 a b\right) \nu
 -(1-b) (1-2 a+b)   \nu ^2-(1-b) b \nu ^3\nonum
 &\quad\quad +(a-b)^2 \gamma ^2 (1+\nu )+\gamma  \left(1-2 a^2-b+2 a b-2   \left(1-a+a^2-2 a b+b^2\right) \nu +(1-b) (1-2 a+2 b) \nu   ^2\right)\biggr]\nonum
&\quad   +\frac{\beta ^2 }{(\gamma^2 -\nu^2 ) (1+\nu ) c_1}\biggr[
2 (1-a)^2   (1+a)-(1-a) \left(2-5 a-a^2+4 b\right) \nu \nonum
&\quad\quad+\left(-2-2 a+6 a^2-3 a^3+\left(3-4  a+3 a^2\right) b+(2-3 a) b^2\right) \nu ^2+\left(2-3 a+3 a^2 b-3 a b^2+b^3\right)
   \nu ^3+(1-b)^2 b \nu ^4\nonum
&\quad\quad +(a-b) \gamma ^2 \left(4 a^2-1-2a+(2-3 a) b+\left((2-a)^2-2 a b+b^2\right) \nu -\left(3 (1-a)^2+(2-a)b-b^2\right) \nu ^2\right)\nonum
&\quad\quad     -(a-b)^3 \gamma ^3 (1+\nu )+ (1-a) \gamma \left(a-2+5 a^2-4 a   b+\left(2-9 a-a^2+8 b\right) \nu\right) \nonum
&\quad\quad+\left(2+5 a-12 a^2+6   a^3-\left(8-12 a+7 a^2\right) b+3 a b^2-b^3\right) \gamma \nu ^2-\left(2-3 a+3 a^2 b-3 a   b^2+b^3\right) \gamma \nu ^3\biggr], 
\end{align}
\begin{align}
 f_7&=  1-\frac{2 \beta }{b (\gamma -\nu ) (1+\nu )} \biggr[(b-1) b \gamma +\left(2-2 a+b-b^2\right) (1-\gamma ) \nu
   +(1-b) b \nu ^2 \biggr]\nonum
&   +\frac{\beta ^2}{b   (\gamma^2 -\nu^2 ) (1+\nu )}
 \biggr[b \gamma    \left((1-a)^2+\left((2-a) a-2 b+b^2\right) \gamma \right)-(1-b)^2 b \nu ^3\nonum
 &\quad
 +\left(-(1-a)^2   (4+3 b)+4 (1-a) (1-2 a+(2-a) b) \gamma  +\left(4 (1-a) a-\left(4-6   a+a^2\right) b-2 b^2+b^3\right) \gamma ^2\right) \nu \nonum
 &\quad
   +\left(4 (-1+a)+(2-3 a) a b+2   b^2-b^3+(1-a) (4-b-3 a b) \gamma \right) \nu ^2\biggr],\\
 f_8&= 1+\frac{2 \beta}{(a-b) (\gamma -\nu )}\biggr[1-a^2+(a-b)^2 \gamma -\left(1-2 a b+b^2\right) \nu\biggr]\nonum
&   -\frac{\beta ^2}{(a-b)   \left(\gamma ^2-\nu ^2\right)}\biggr[
2(-1+ a+ a^2- a^3)-a \gamma( 1  + 2 a - 3 a^2) -(a^3-b^3) \gamma ^2-b^2 \gamma    \left(2+2 a^2+a (-4+3 \gamma )\right)\nonum
&\quad
+b \left(-2 (1-a)^2   (1+a)+\left(1+4 a-7 a^2+2 a^3\right) \gamma +3 a^2 \gamma ^2\right)\nonum
&\quad
- \nu (1-a) (\gamma -1) \left((a-5) a+\left(5-3 a+2   a^2\right) b+2 (1-a) b^2\right)  \nonum
&\quad
-\left(-2+a+\left(-1+6 a-2   a^2\right) b+\left(-2+a-2 a^2\right) b^2+b^3\right) \nu ^2\biggr],\\
 f_9&= 1+2 (a-b) \beta 
+\frac{\beta ^2}{\left(\gamma ^2-\nu ^2\right) c_1}\biggr[
-2 (1-a)^2 (1+a)-(a-b)^3 \gamma ^3+(1-a)^2  (4+a+2 b) \nu-(1-b) b (1-2 a+b) \nu ^3\nonum
& -\left(2-5 a+4 a^2+\left(1-2 a-a^2\right) b+a b^2\right) \nu   ^2
-(a-b) \gamma ^2 \left(1-a (2-b)-\left((1-a)^2-a   b+b^2\right) \nu \right)\nonum
&  -\gamma  \left((1-a)^2 (-2-3 a+2 b)+2 \left(2-3
   a+a^3\right) \nu +\left(-2+5 a-4 a^2+\left(-2+4 a+a^2\right) b-3 a b^2+b^3\right)
   \nu ^2\right)\biggr],\\
 f_{10}&=\frac{4 (1-a)  (1-\gamma ) d_1}{\gamma^2 -\nu^2 }\beta  (1+(a-b) \beta ),\\
 f_{11}&=1-\frac{2 \beta  (-1+a-a \gamma +b (-1+a+\gamma )+(-1+a b) \nu )}{\gamma +\nu   }\nonum
& +\frac{\beta ^2}{\gamma^2 -\nu^2 } \biggr[(a-b)^2 \gamma ^2
+ \nu  \left((1-a) \left(a-3+2  b^2\right)-(1-b) (1+b-2 a b) \nu \right)+(1-a) \gamma  \left(1+a-2  b^2+\left(3-a-2 b^2\right) \nu \right)\biggr],\\
f_{12}&=f_1+\frac{c_3 \left(f_1-f_3\right)}{(a+1) b (1-\gamma ) (\nu +1)},\\
f_{13}&=f_7+\frac{\left(b (\gamma-\nu^2) -(2+b) (1-\gamma ) \nu \right) f_{10}}{2 b (1+\nu ) d_1},
\end{align}
\begin{align}
 f_{14}&=1-\frac{2 \beta }{d_2} \biggr[ b \left(-1+a^2+\gamma -2 a^2 \gamma -(1-2 a) b \gamma   +(a-b)^2 \gamma ^2\right)\nonum
 &\quad+\left(-2+\left(2+a^2\right) b+(1-2 a) b^2-2   \left(-1+b+a^2 b-2 a b^2+b^3\right) \gamma +b (-a+b)^2 \gamma ^2\right) \nu
\nonum
&\quad   +\left(2-b-2 a b^2+b^3+\left(-2+b+(1+2 a) b^2-2 b^3\right) \gamma \right) \nu
   ^2+(-1+b) b^2 \nu ^3\biggr]\nonum
&   +\frac{\beta ^2}{\left(\gamma ^2-\nu ^2\right) d_2} \biggr[
b \gamma  \left(2 (1-a)^2   (1+a)+(1-a) \left(-2+a+5 a^2-4 a b\right) \gamma \right. \nonum
&\quad\quad\left. +\left(a \left(-1-2 a+4   a^2\right)+\left(1+4 a-7 a^2\right) b+(-2+3 a) b^2\right) \gamma ^2-(a-b)^3   \gamma ^3\right) \nonum
&\quad +\left(-2 (1-a)^2 (1+a) (2+b)+2 (1-a)^2 \left(5+6 a+4 a b-2   b^2\right) \gamma \right.\nonum
&\quad \quad\left. +\left(-6+4 a+16 a^2-12 a^3+\left(2-22 a+26 a^2-11 a^3\right)
   b+\left(9-16 a+11 a^2\right) b^2+(2-3 a) b^3\right) \gamma ^2\right.\nonum
&\quad\quad\left. -2 \left((3-2 a)
   a^2-3 a \left(2-2 a+a^2\right) b+\left(3-4 a+5 a^2\right) b^2-3 a b^3+b^4\right)
   \gamma ^3+b (-a+b)^3 \gamma ^4\right) \nu\nonum
&\quad  +\left((1-a) \left(2-6 a+4   a^2+\left(2-9 a+3 a^2\right) b+4 b^2\right)\right.\nonum
&\quad \quad
+\left(6 (1-a)^2 (-1+2   a)+\left(-12+37 a-34 a^2+8 a^3\right) b+\left(-13+20 a-5 a^2\right) b^2+(2-3 a)
   b^3\right) \gamma \nonum
&\quad \quad+\left(4-24 a+30 a^2-12 a^3+\left(18-39 a+32 a^2-7 a^3\right)
   b+2 \left(5-10 a+4 a^2\right) b^2\right) \gamma ^2\nonum
&\quad \quad\left.+\left(2 a \left(4-5 a+2   a^2\right)+\left(-8+13 a-10 a^2+2 a^3\right) b+\left(-3+4 a-3 a^2\right) b^2+(2+3
   a) b^3-2 b^4\right) \gamma ^3\right) \nu ^2\nonum
&\quad +\left(2 (a-2) a-\left(-10+14 a-10   a^2+a^3\right) b+\left(3-8 a+a^2\right) b^2+(-2+3 a) b^3\right.\nonum
&\quad \quad\left.
+2 \left(-1+4 a-2   a^2+\left(-8+14 a-10 a^2+a^3\right) b-\left(3-8 a+a^2\right) b^2-3 a
   b^3+b^4\right) \gamma \right.\nonum
&\quad \quad\left. +\left(2 (-1+a)^2-\left(-6+14 a-10 a^2+a^3\right)
   b+\left(5-8 a+a^2\right) b^2+(-2+3 a) b^3\right) \gamma ^2\right) \nu   ^3-(1-b)^2 b^2 \nu ^5\nonum
&\quad +\left(2-(2+a) b+\left(2-4 a+a^2\right) b^2+3 a b^3-b^4+\left(-2+(2+a)
   b-\left(1-4 a+a^2\right) b^2-(2+3 a) b^3+2 b^4\right) \gamma \right) \nu   ^4  \biggr],\\
f_{15}&=1-\frac{2 \beta }{(\gamma -\nu ) \left(c_3-(1-a b) (1-\gamma ) (1+\nu )\right)}\biggr[
1-a^2-\left(2+a^2+a \left(-2-2 b+b^2\right)\right) \nu \nonum
&+\left(1-2 (1-a) b-(1+a)   b^2+b^3\right) \nu ^2-(1-b) b^2 \nu ^3-(a-b) \gamma ^2 \left(a-b+b^2+\left(-2+a-b+b^2\right) \nu
   \right)\nonum
&+\gamma  \left(-1+2 a^2-2 a b+a b^2+2 \left((1-a)^2+b-2 a b+(1+a) b^2-b^3\right) \nu +\left(-1+2   (1-a) b+(2+a) b^2-2 b^3\right) \nu ^2\right)\biggr] \nonum
& +\frac{\beta ^2}{(\gamma^2 -\nu^2 ) \left(c_3-(1-a b) (1-\gamma )   (1+\nu )\right)}
 \biggr[ -2 (1-a)^2 (1+a) (1+b)\nonum
 &\quad-(1-a) \left(1+5 a-2 a^2+\left(-4+3 a-3 a^2\right) b-2 (1-a)   b^2\right) \nu \nonum
 &\quad +\left(4-6 a+3 a^2-\left(-2+8 a-4 a^2+a^3\right) b+\left(2-2 a+3 a^2\right) b^2-a b^3\right)
   \nu ^2 \nonum
 &\quad+\left(-1+(4-3 a) b+\left(-1+2 a+a^2\right) b^2-(2+a) b^3+b^4\right) \nu ^3+(-1+b)^2 b^2 \nu
   ^4 \nonum
 &\quad+(a-b)^2 \gamma ^3 \left(-1+2 a+(-2+a) b+b^2+\left(-3+2 a+(-2+a) b+b^2\right) \nu \right) \nonum
 &\quad+\gamma ^2
   \left(-1+2 a+4 a^2-6 a^3-\left(2+5 a-14 a^2+4 a^3\right) b+\left(4-10 a+3 a^2\right) b^2+a b^3\right.\nonum
   &\quad \quad \left. +\left(-2-4
   a+13 a^2-6 a^3+\left(8-22 a+18 a^2-5 a^3\right) b+\left(7-14 a+5 a^2\right) b^2+(2+a) b^3-b^4\right) \nu\right.\nonum
   &\quad \quad \left. 
   +\left(3 (-1+a)^2-(-2+a) (-1+a)^2 b+\left(1-4 a+2 a^2\right) b^2+2 b^3-b^4\right) \nu ^2\right) \nonum
 &\quad+\gamma 
   \left((-1+a) \left(-3+a+6 a^2+\left(-4-5 a+5 a^2\right) b-2 (-1+a) b^2\right)\right.\nonum
   &\quad \quad \left. +(-1+a) \left(-3-11 a+6
   a^2+\left(12-11 a+7 a^2\right) b-6 (-1+a) b^2\right) \nu\right.\nonum
   &\quad \quad \left.  -\left(7-12 a+6 a^2+\left(4-13 a+8 a^2-2 a^3\right)
   b+\left(5-6 a+5 a^2\right) b^2-(2+a) b^3+b^4\right) \nu ^2\right.\nonum
   &\quad \quad \left. +\left(1+(-4+3 a) b-\left(-1+2 a+a^2\right)
   b^2+(2+a) b^3-b^4\right) \nu ^3\right) \biggr],        
   \end{align}
    \begin{align}
f_{16} &= 1-\frac{2 \beta  \left(-1+a^2+(a-b)^2 \gamma ^2+(1-2 a+b) \nu +(1-b) b \nu ^2-\gamma  \left(-1+2 a^2+b-2 a
   b+(1-2 a+b) \nu \right)\right)}{(\gamma +\nu ) c_1}\nonum
&   +\frac{\beta ^2}{\left(\gamma ^2-\nu ^2\right) c_1}\biggr[ 2 (1-a)^2 (1+a)-(a-b)^3 \gamma ^3-(1-a) \left(4+a^2-a (1+4 b)\right) \nu \nonum
&\quad+\left(2-3 a-\left(1-4 a+a^2\right) b+(-2+a) b^2\right) \nu   ^2+(1-b)^2 b \nu ^3\nonum
&\quad+(a-b) \gamma ^2 \left(-1-2 a+4 a^2+(2-3 a) b+\left((-1+a)^2+(2-3 a) b+b^2\right) \nu
   \right)\nonum
&\quad+\gamma  \left((1-a) \left(-2+a+5 a^2-4 a b\right)+2 (1-a) \left(2-a+a^2-4 a b+2 b^2\right) \nu\right)
\nonum
&\quad   -\left(2-3 a+(4-a) a b-(4-a) b^2+b^3\right)\gamma \nu ^2\biggr],\\    
 f_{17}& =1+\frac{2 \beta  (1-a+(a-b) \gamma +(1-b) \nu )}{\gamma +\nu }\nonum
&+\frac{\beta ^2 \left((a-b)^2 \gamma ^2
+ \nu    \left((1-a) (1-3 a+2 b)-(1-b)^2 \nu \right)+(1-a) \gamma  (1+a-2 b-\nu +3 a \nu -2 b \nu   )\right)}{\gamma^2 -\nu^2},       \\
f_{18}& =1+\frac{2 \beta  \left(1-a^2+a (a-b) \gamma +(2-a) (a-b) (1-\gamma ) \nu -(1-a b) \nu ^2\right)}{(1-\nu )
   (\gamma +\nu )}\nonum
&   + \frac{\beta ^2}{(\gamma^2 -\nu^2 ) (1-\nu )} \biggr[ 2 (1-a)^2 (1+a)-(1-a) \left(3+2 a^2-a (1+4 b)\right) \nu +\left((a-2)   a+2 (3-2 a) a b-(3-2 a) b^2\right) \nu ^2\nonum
&\quad   +(1-b) (1+(1-2 a) b) \nu ^3+(a-b)^2 \gamma ^2 (-1+2 a+(-3+2 a)   \nu )\nonum
&\quad+(1-a) \gamma  \left(-1+a+4 a^2-4 a b+\left(2-2 a+4 a^2-8 a b+4 b^2\right) \nu +\left(-1+a-4 a b+4   b^2\right) \nu ^2\right) \biggr],   \\
f_{19}&=1+\frac{2 \beta  (1-a+(a-b) \gamma -(1-b)\nu  )}{\gamma -\nu }+\frac{\beta ^2 \left(1-a^2-2 b (1-a (1-\gamma ))+a^2 \gamma +b^2 \gamma -(1-b)^2 \nu \right)}{\gamma -\nu   }.
\end{align}

%%%%%%%%%%
% g_i
%%%%%%%%%%

\subsection{$g_1,\dots,g_{13}$ and $\tilde{g}_1$}
For the metric functions, we have
 \begin{align}
g_1 & =f_{13} f_{14}-\frac{c_1 c_3 \left(f_{13} f_{14}-f_{16} f_{19}\right)}{2 (a-b) (1-\gamma )^2 \nu }+\frac{(1-\nu )
   c_3 f_3 f_{10}}{2 (a-b) (1-\gamma ) (1+\nu ) d_1},
\label{eq:def-g1}\\
g_2&=\Delta+\frac{c_3 \left(\Delta-f_3 f_4\right)}{d_3}, \label{eq:def-g2}\\
g_3 &=f_{14}f_{18}-\frac{d_1 \left(f_{14} f_{18}-f_2 f_{17}\right)}{(1-\gamma ) (1+\nu ) \left(a   c_1-1+\nu \right)}-\frac{b \nu  (\gamma -\nu ) f_{10} f_{12}}{(1-\gamma ) (1-\nu^2 ) \left(a   c_1-1+\nu \right)},\\
g_4 &=\Delta+\frac{1}{d_4}\biggr[-(1-\gamma )^2 (1-\nu )^2 \nu  d_1 \left(\Delta -f_1^2\right)
-\frac{8 \nu  d_1 \left(d_1-(1+a) (1-\gamma )   (1+\nu ) c_1\right) \left(\Delta -f_1 f_2\right)}{1+a}\nonum
&+2 (1-\gamma ) (1-\nu ) \nu  \left(-2-3 \nu +3 \nu   ^2\right) d_1 \left(\Delta -f_2^2\right)-\frac{1}{2} (1-\nu ) (3-\nu ) d_2^2
   \left(\Delta-f_{14}^2\right)\nonum
&-\frac{2 (\gamma -\nu ) (1-\nu )^3 c_3 \left(c_3+ b(1+a)  (1-\gamma ) (1+\nu   )\right) \left(\Delta -f_3 f_4\right)}{1+a}+2 (1-\gamma ) (1-\nu )^2 \nu  c_2^2   \left(\Delta -f_5^2\right)\nonum
&+\frac{1}{2} (\gamma -\nu ) (1+\nu ) \left(3-2 \nu +\nu ^2\right) c_1^2 c_3
   \left(\Delta -f_6^2\right)
   +(1-\nu ) \nu ^2 \left(c_3-2 (1-\gamma ) \nu \right) d_1 \left(\Delta -f_7^2\right)\nonum
   &+2
   (a-b)^2 (1-\gamma )^3 (1-\nu ) (\gamma -\nu ) \nu ^3 \left(\Delta -f_8^2\right)+\frac{(\gamma -\nu ) (-1+\nu )^2
   \nu ^2 (\gamma +\nu ) c_3 f_{10}^2}{(1+\nu ) d_1}\biggr], \label{eq:def-g4}\\
g_{5} & =\Delta -\frac{d_1 \left(\Delta -f_1 f_2\right)}{a d_1+\left(1-a^2\right) (1-\gamma ) (1+\nu ) c_1},\\   
g_6 &=f_8^2+\frac{2 (1-\gamma )^2 (1-\nu )^2 \nu  d_1 \left(f_1^2-f_8^2\right)}{(1+\nu ) d_5}+\frac{(1-\gamma )^2   (1-\nu )^4 c_3 \left(f_3^2-f_8^2\right)}{(1+\nu ) d_5},\\
g_7 &= g_8 +\frac{c_3 f_{10}^2 (\nu -1)^2 \nu  \left(\gamma ^2-\nu ^2\right)}{d_1 d_6 (\nu +1)},\\
g_8 &=f_{14}^2-\frac{2 (1-\gamma ) (1-\nu )^2 \nu  d_1 \left(f_{14}^2-f_2^2\right)}{d_6}+\frac{(\gamma -\nu )
   (1-\nu )^2 (1+\nu ) c_1^2 c_3 \left(f_{14}^2-f_6^2\right)}{2 d_6 \nu },\\
g_9&=f_8 f_{18} +\frac{(2+\nu ) f_1 f_{10}}{(a-b) (1-\gamma ) (1-\nu^2 )},\\
g_{10}&=f_{14} f_{18}-\frac{b f_{10} f_{12} (\nu +1) (\gamma -\nu )}{2 d_2 (\nu -1)},\\
g_{11}&=f_{16}  f_{15}-\frac{(1-\gamma ) \left(4+\nu -\nu ^2\right) f_1 f_{10}}{(1+\nu ) \left(2 (a-b) (1-\gamma )^2   (1-\nu ) \nu -b (1+\nu ) d_1\right)}-\frac{(a-b) (1-\gamma )^2 (1-\nu )^2 \left(f_{18} f_8-f_{16} f_{15}\right)}{2 (a-b) (1-\gamma )^2 (1-\nu ) \nu -b (1+\nu ) d_1}.
\end{align}
Additionally, we also define
\begin{align}
\tilde{g}_1 &=  g_{1}+\frac{\nu c_3 f_3 f_{10} }{(1-\gamma ) d_1 (\nu +1) (a-b)}\nonum
&= f_{13} f_{14}+ \frac{c_3 f_3 f_{10}}{2 (a-b) (1-\gamma ) d_1}-\frac{c_1 c_3\left(f_{13} f_{14}-f_{16}   f_{19}\right)}{2 (a-b) (1-\gamma )^2 \nu },\\
g_{12} &= f_{5}f_{13}+\frac{c_3(f_4 f_{17}-f_{5}f_{13})}{2\nu (1-\gamma)(1-ab)},\\
  g_{13} &= f_8 f_{18}-\frac{f_1 f_{10}}{2 (1-\gamma ) (1-\nu ) (b-a)}.
\end{align}

\end{document}